\documentclass{article}

\usepackage{PRIMEarxiv}

\usepackage[utf8]{inputenc} 
\usepackage[T1]{fontenc}    
\usepackage{hyperref}       
\usepackage{url}            
\usepackage{booktabs}       
\usepackage{amsfonts}       
\usepackage{nicefrac}       
\usepackage{microtype}      
\usepackage{lipsum}
\usepackage{fancyhdr}       
\usepackage{graphicx}       
\usepackage{amsmath}
\usepackage{amssymb}
\usepackage{amsthm}
\usepackage{mathrsfs}
\usepackage{centernot}
\usepackage{graphicx}
\usepackage{colortbl}
\usepackage{marvosym}
\usepackage{caption}
\usepackage{subcaption}
\usepackage{natbib}
\usepackage{authblk}
\usepackage{booktabs}
\usepackage{longtable}
\usepackage{float}
\usepackage{tikz}
\usepackage{tikz-3dplot}
\usetikzlibrary{calc}
\hypersetup{colorlinks, 
	citecolor=jgured,
	urlcolor=jgured,
	linkcolor=jgured}
\usepackage{orcidlink}	
\usepackage{fontawesome5}
\definecolor{jgured}{cmyk}{0,1,.8,.2}
\definecolor{jgudarkgrey}{cmyk}{0,0,0,.7}
\definecolor{jgulightgrey}{cmyk}{0,0,0,.4}

\newcommand{\labelcentroid}[4]{%
	\path let \p1 = (#1), \p2 = (#2), \p3 = (#3),
	\n1 = {(\x1+\x2+\x3)/3}, \n2 = {(\y1+\y2+\y3)/3}
	in node at (\n1,\n2) {#4};
}

\title{Do cyclical majorities matter empirically beyond the question of whether a Condorcet winner exists?
\thanks{\textit{\underline{Citation}}: 
\textbf{Authors. Title. Pages.... DOI:000000/11111.}} 
}

\author{
  Salvatore Barbaro, David Bustamante Lazo \\
  Department of Business and Economics \\
  Johannes-Gutenberg University Mainz \\
  Mainz, Germany\\
  \texttt{\{Salvatore Barbaro\}sbarbaro@uni-mainz.de} \\ 
  \texttt{\{David Bustamante Lazo\}davidbustamantelazo@uni-mainz.de} 
}

\begin{document}
\maketitle

\begin{abstract}
Recent empirical evidence suggests that democratic elections virtually always have a Condorcet winner, implying that Condorcet cycles among the leading candidates or parties are empirically rare. However, the existence of a Condorcet winner does not imply the absence of cyclical majorities: with more than three alternatives, cycles may occur \emph{below} the Condorcet winner.

To assess the overall empirical prevalence of cyclical majorities, we analyze more than 7,200 triples of parties and candidates. A key challenge is statistical inference. While previous research frequently relies on bootstrapping, this approach is impractical for the large number of triples considered here. We therefore introduce the Dirichlet Monte Carlo Perturbation (DMCP), a novel method for statistical inference in the analysis of majority cycles. Our results show that Condorcet cycles are empirically rare and that this finding is statistically robust.
\end{abstract}


\section{Introduction}\label{intro}
Despite its central role in social choice theory, the empirical relevance of the Condorcet paradox has not yet been examined comprehensively. Existing empirical studies generally investigate whether a Condorcet winner exists in democratic elections \citep{Lachat2024, Desai2025, BarbaroKurella2025}. Although this provides important evidence on the core stability of majority rule, it does not establish whether cyclical majority relations occur within subsets of alternatives. In an election with several candidates or parties, an overall Condorcet winner may coexist with a cycle across three or even more of the remaining alternatives \citep{SenPattanaik1969}. 

Recent empirical assessments represent an important step beyond simulation-based approaches to estimating the probability of the Condorcet paradox. Simulation-based analyses require assumptions about the frequencies with which distributions of voters' preference orderings occur. Prominent examples include the impartial culture and impartial anonymous culture models \citep{Balasko1997, Sauermann2022,Pittel2025, Dumitru2026, Kim2026}. Such assumptions have long been questioned \citep[Ch.~10.2]{Sen2017}. Indeed, analyses based on real-world survey data yield a substantially different picture of the threat that no Condorcet winner exists. 

Aside from the assessments of cyclical majorities, a growing empirical literature uses survey data to study, i.a., Condorcet efficiency, core emptiness, and electoral outcomes under various voting rules \citep{Abramson2007, Abramson2013, Darmann2023, Lachat2024}. Because these data record the preferences of a finite sample of respondents, however, an estimated electoral outcome is surrounded by statistical uncertainty and thus raises the question of statistical inference.

Addressing statistical inference for social choice phenomena - but not confined to them - creates a substantial computational problem. The predominant non-parametric approach to assessing sampling uncertainty is bootstrapping, which evaluates the statistical robustness of an outcome across repeated samples drawn from the empirical distribution \citep{Regenwetter2007, Coleman2018, Hussain2020, Darmann2023, Lachat2024, Maciel2024, Capeau2025, BarbaroKurella2025}. Each replication requires drawing a new respondent-level sample and recalculating the relevant electoral outcome. When the analysis covers numerous elections and every available combination of parties or candidates, the number of calculations increases rapidly.

For example, replicating the results in \cite{BarbaroKurella2025} takes approximately 26 hours\footnote{
  Including two resampling methods: bootstrapping and a random-noise approach
} on a 40-core high-performance computing (HPC) cluster. Reliance on specialised infrastructure creates obstacles to open, reproducible research and entails non-negligible energy costs. A single 26-hour HPC run consumes roughly 6 kWh of electricity, comparable to the average daily electricity consumption of a two-person household in Europe.

The computational burden is even higher when the outcome of interest is rare and discrete. Estimating a small probability with adequate Monte Carlo precision requires a large number of replications; with too few replications, the estimated prevalence may be sensitive to Monte Carlo variation \citep{Haan2022}. Increasing the number of bootstrap replications improves precision but may render a comprehensive analysis expensive and thus impractical. 

About the particular evaluation of cyclical majorities, the computational burden remains high but manageable as long as the analysis focuses exclusively on the existence of a Condorcet winner. For example, the widely used CSES dataset \citep{CSES2020} covers approximately 220 elections, implying roughly 220 inference problems — one for each election and its relevant set of alternatives. By contrast, assessing statistical inference for all triples increases this number to approximately 7,200, substantially raising the computational burden. Against this background, the use of bootstrapping as the default method for statistical inference warrants reconsideration.

In this paper, we introduce a simple, resource-efficient, and flexible inference procedure, which we term \textit{Dirichlet Monte Carlo Perturbation} (DMCP). The procedure permits substantially more replications without repeatedly resampling and processing the complete respondent-level dataset. It retains the non-parametric character of the analysis and can be applied to different social choice criteria and voting rules.

We apply DMCP to assess the empirical prevalence of cyclical majorities and compare its results with those obtained through bootstrapping. However, the potential applicability of DMCP extends well beyond this particular research question. 

DMCP builds on the evaluation of social science outcomes in a simplex. For the purposes of this paper, DMCP builds on the representation of electoral outcomes as functions defined on points in a multidimensional simplex. For example, individual preferences can be classified into $k=12$ outcome-relevant preference-ordering categories in a three-alternative election. An empirical proportion represents each category. Because these proportions are non-negative and sum to one, the observed preference profile corresponds to a point in a $(k-1)$-dimensional simplex. This is a well-established insight in social choice theory \citep[see][]{Saari1995}. A voting rule or social choice criterion can therefore be interpreted as a mapping from this simplex to an outcome of investigation. 

The procedure evaluates the robustness of an observed outcome by exploring a local Dirichlet neighbourhood around the empirical preference profile. We generate Dirichlet perturbations whose expected composition corresponds to the observed empirical proportions and apply the relevant electoral rule or majority criterion to each perturbed profile. A precision parameter controls the dispersion of the perturbations around the empirical composition. The resulting distribution of outcomes indicates how sensitive the observed classification is to variation in the estimated preference shares.

The central difference between DMCP and conventional bootstrapping lies in the object being perturbed. For a given candidate triplet, DMCP operates directly on the $k=12$ proportions representing the possible preference orderings while preserving the simplex constraint. Each replication, therefore, generates a 12-component preference-share vector that lies in an 11-dimensional simplex. Bootstrapping, by contrast, draws a new sample of the same size as the original dataset, then reconstructs the preference profile, and finally calculates the electoral outcome.

For example, the \citeauthor{CSES2020} dataset for the 2019 Indian national election contains more than 13{,}000 respondents and nine candidates, corresponding to 84 distinct candidate triplets. Conducting 10{,}000 bootstrap replications requires approximately 130 million respondent-level draws per election analysis. The corresponding DMCP procedure generates 10{,}000 compact preference-share vectors for each triplet, amounting to 840{,}000 vectors across all 84 triplets. DMCP thus replaces the repeated generation and processing of large respondent-level samples with the direct perturbation of finite-dimensional representations of the estimated preference distribution.

In order to demonstrate DMCP and to compare computational effort and outcomes, we initially apply DMCP to the 2011 Swiss National Election and benchmark its results directly against conventional bootstrapping. The seven parties included in the election yield 35 distinct party triplets. Across these triplets, DMCP and bootstrapping produce closely comparable estimates of the frequency with which cyclical majorities arise, but differ markedly in computational cost. Whereas the bootstrap analysis requires about 100 minutes on a high-performance computing facility with multi-core parallelisation, DMCP produces the same results in about one second on a standard computer.

This computational gain enables us to extend the investigation to 7{,}270 party triplets from 222 parliamentary elections, drawing on preference data from more than 380{,}000 respondents. For each triplet, we generate 10{,}000 Dirichlet perturbations and determine how frequently the resulting majority relation is cyclical. To our knowledge, this is the first large-scale inferential assessment of cyclical majorities across such an extensive collection of empirical preference profiles.

\section{The Model}\label{model}
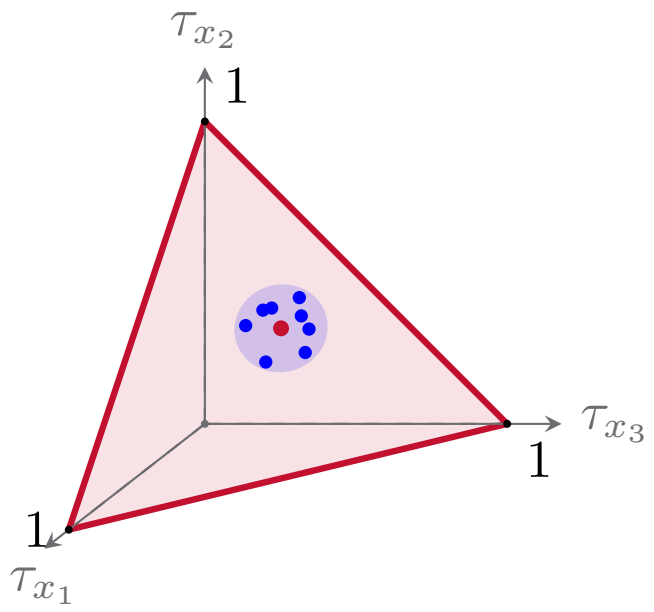
\begin{figure}[h]
	\centering
	\begin{subfigure}[t]{0.48\textwidth}
        \centering
\begin{tikzpicture}[scale=0.5,
    >=stealth, line join=round, x={(4cm,0cm)}, y={(-1.8cm,-1.4cm)}, z={(0cm,4cm)} ]

\coordinate (O) at (0,0,0);
\coordinate (A) at (1,0,0);
\coordinate (B) at (0,1,0);
\coordinate (C) at (0,0,1);

\draw[dashed,jgudarkgrey] (O) -- (A);
\draw[dashed,jgudarkgrey] (O) -- (B);
\draw[dashed,jgudarkgrey] (O) -- (C);

\fill[jgured,opacity=0.12]
    (A) -- (B) -- (C) -- cycle;

\draw[very thick,jgured]
    (A) -- (B) -- (C) -- cycle;

\draw[->,jgudarkgrey] (O) -- (1.18,0,0)
    node[right] {$\tau_{x_{3}}$};

\draw[->,jgudarkgrey] (O) -- (0,1.18,0)
    node[below] {$\tau_{x_{1}}$};

\draw[->,jgudarkgrey] (O) -- (0,0,1.18)
    node[above] {$\tau_{x_{2}}$};

\fill[jgudarkgrey] (O) circle (1.5pt);

\fill (A) circle (1.5pt);
\node[below right] at (A) {$1$};

\fill (B) circle (1.5pt);
\node[left] at (B) {$1$};

\fill (C) circle (1.5pt);
\node[above right] at (C) {$1$};
\coordinate (P) at (0.36,0.24,0.40);

\fill[blue,opacity=0.15]
    plot[domain=0:360,samples=100,variable=\t]
    (
        {0.36+0.12*cos(\t)},
        {0.24+0.12*cos(\t-120)},
        {0.40+0.12*cos(\t+120)}
    ) -- cycle;

\foreach \a/\b/\c in {
    0.30/0.24/0.46,
    0.38/0.15/0.47,
    0.43/0.19/0.38,
    0.44/0.24/0.32,
    0.35/0.33/0.32,
    0.27/0.30/0.43,
    0.32/0.22/0.46,
    0.40/0.18/0.42
}{
    \fill[blue] (\a,\b,\c) circle (2.5pt);
}

\fill[jgured] (P) circle (3pt);
\end{tikzpicture}	
\caption{Estimated preference profile and selected Dirichlet perturbations on the simplex.}
\label{fig.simplex}
\end{subfigure}
    \hfill
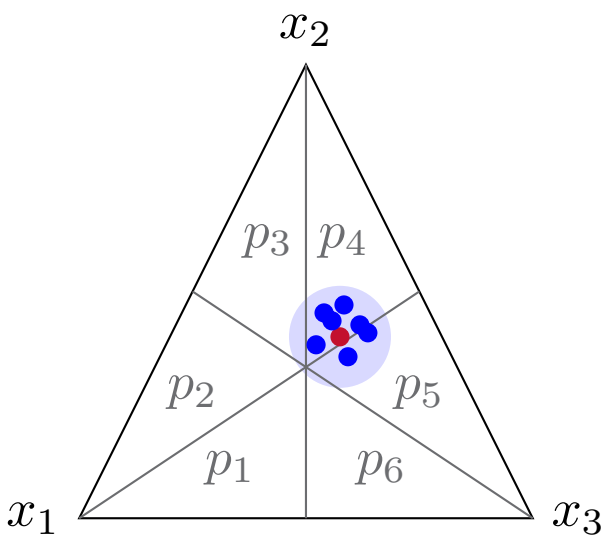
    \begin{subfigure}[t]{0.48\textwidth}
        \centering
\begin{tikzpicture}[scale=0.75,text=jgudarkgrey]
    \coordinate (D) at (0,0);
    \coordinate (E) at (4.0,0);
    \coordinate (F) at (2.0,4);
    \coordinate (M) at (2.0,0); 
    \coordinate (N) at (3.0,2);
    \coordinate (O) at (1.0,2);
    \coordinate (P) at (2.0, 1.33);
    \coordinate (Q) at (2.3,1.6); 

\begin{scope}
\clip (D) -- (E) -- (F) -- cycle;
\fill[blue, opacity=0.15] (Q) circle [radius=0.45cm];
\end{scope}

\draw[black] (D) node[left] {$x_1$} -- (E) node[right] {$x_3$} -- (F) node[above] {$x_2$} -- cycle;
\draw[jgudarkgrey] (F) -- (M); 
\draw[jgudarkgrey] (D) -- (N);
\draw[jgudarkgrey] (E) -- (O);

\labelcentroid{D}{M}{P}{$p_{1}$}
\labelcentroid{D}{O}{P}{$p_{2}$}
\labelcentroid{M}{E}{P}{$p_6$}
\labelcentroid{E}{N}{P}{$p_5$}
\labelcentroid{N}{F}{P}{$p_4$}
\labelcentroid{F}{O}{P}{$p_3$}

\fill[jgured] (Q) circle (2.4pt);

\fill[blue]
    ($(Q)+( 5pt,  3pt)$) circle (2.4pt)
    ($(Q)+(-4pt,  6pt)$) circle (2.4pt)
    ($(Q)+( 2pt, -5pt)$) circle (2.4pt)
    ($(Q)+(-6pt, -2pt)$) circle (2.4pt)
    ($(Q)+( 7pt,  1pt)$) circle (2.4pt)
    ($(Q)+(-2pt,  4pt)$) circle (2.4pt)
    ($(Q)+( 1pt,  8pt)$) circle (2.4pt);
    
\end{tikzpicture}
\caption{Estimated preference profile and selected Dirichlet perturbations in the representation triangle (Saari ternary).}
\label{fig.simplex01}
	\end{subfigure}	
    \caption{Two geometric representations of a point estimate and its surrounding Dirichlet perturbations: the simplex in barycentric coordinates and the representation triangle in Cartesian coordinates.}
\end{figure}

Consider a finite set of alternatives $\mathscr{B}=\{x_1,\ldots,x_m\}$. Individuals’ preferences over $\mathscr{B}$ can be classified into $\mathfrak{F}_m$ quasi-orderings, where $\mathfrak{F}_{m}$ denotes the Fubini number (e.g.\ $\mathfrak{F}_3 =13$, $\mathfrak{F}_4 =71$). Let $p_i\ge 0$ denote the sample proportion associated with quasi-ordering $i \in (1, \ldots, \mathfrak{F}_m)$. Since each individual exhibits exactly one quasi-ordering, $\sum_i p_i=1$ applies. For example, in a three-alternative setup and confined to the anti-symmetric (strict) part of the preference relations, the six orderings ($p_1, \ldots, p_6$) are allocated in the representation triangle \citep{Saari2026}, as depicted in Fig.~\ref{fig.simplex01}. In general, preferences can be represented by a compositional vector in the $\left(\mathfrak{F}_m - 1\right)$-dimensional simplex: 

\begin{equation*}
\Delta^{\left(\mathfrak{F}_m - 1\right)}\equiv \left\{\mathbf{p}\in\mathbb{R}^{\mathfrak{F}_m }\ \middle|\ \forall i\in\{1,\ldots,\mathfrak{F}_m\}: p_i\ge 0,\ \sum_i p_i=1\right\}.
\end{equation*}

A particular profile corresponds to a point in $\Delta^{\left(\mathfrak{F}_m - 1\right)}$. When preference information is obtained from a survey, this point is subject to sampling uncertainty. If the object of interest were a scalar quantity, this uncertainty would typically be summarised by a confidence interval. This is not applicable because most of the estimates are of interest to researchers in social choice. For example, we cannot calculate confidence intervals around an estimated electoral winner. Therefore, the researcher's objective is to characterise the associated uncertainty region with suitable methods. As mentioned in the Introduction, the default method here is bootstrapping.

Formally, let $\hat{\mathbf{p}} \in \Delta^{(\tilde{s}_n-1)}$ denote the estimated preference profile, represented by the red dot in both panels of Fig.~\ref{fig.simplex}. Uncertainty is captured by a closed metric neighbourhood,
\[
B_\varepsilon(\hat{\mathbf{p}}) \equiv
\{\mathbf{p} \in \Delta^{(\tilde{s}_n-1)}
\mid d(\mathbf{p},\hat{\mathbf{p}}) \leq \varepsilon\},
\]
where $d(\cdot,\cdot)$ denotes an appropriate metric on the simplex. The shaded regions in Fig.~\ref{fig.simplex} provide schematic illustrations of this metric neighbourhood.

To characterise the uncertainty surrounding the estimated preference profile, DMCP generates $N$ perturbations around $\hat{\mathbf{p}}$, some of which are illustrated by the blue points in Fig.~\ref{fig.simplex}. Specifically, we draw perturbed compositions from a Dirichlet distribution parameterised by the observed frequency vector $\mathbf{n}$ of quasi-orderings in the sample:
\begin{equation*}
    \tilde{\mathbf{p}} \sim \mathrm{Dirichlet}(\boldsymbol{\alpha}),
    \qquad \boldsymbol{\alpha} = \phi\,\mathbf{n},
\end{equation*}
where $\phi>0$ is a scaling parameter controlling the dispersion around the empirical composition. Let $n=\sum_j n_j$ denote the sample size and $\alpha_0=\sum_j \alpha_j=\phi n$ the concentration parameter of the Dirichlet distribution. Under this parametrisation, the expected value satisfies 
\begin{equation*}
\mathbb{E}[\tilde p_i] = \frac{\alpha_i}{\alpha_0}
    = \frac{\phi n_i}{\phi n} = \frac{n_i}{n} = \hat p_i.
\end{equation*}

Setting $\phi=1$ centres the Dirichlet distribution on the observed preference proportions, with a total concentration parameter equal to the sample size. Larger values of $\phi$ increase this concentration, producing perturbations that remain closer to the empirical profile, whereas smaller values result in greater dispersion.

We adopt $\phi=1$ as our baseline specification because it provides a natural approximation to the sampling variability of the observed preference proportions. Under our parametrisation $\boldsymbol{\alpha}=\phi\mathbf{n}$, the total concentration parameter is $\alpha_0=\phi n$, and the variance of a Dirichlet-perturbed proportion is
\begin{equation*}
    \operatorname{Var}(\tilde p_i)
    = \frac{\hat p_i(1-\hat p_i)}{\phi n+1}.
\end{equation*}
Setting $\phi=1$ therefore yields a variance that closely  approximates the multinomial sampling variance, estimated by $\hat p_i(1-\hat p_i)/n$, particularly for large samples. The baseline specification thus generates perturbations that are centred on the empirical preference profile and approximately reproduce the sampling variability expected under multinomial sampling. 

While this provides a statistical rationale for adopting $\phi=1$, the choice of the scaling parameter is not uniquely determined. We therefore assess the robustness of our findings to alternative values of $\phi$, both below and above unity, corresponding to greater and lesser dispersion, respectively. As demonstrated in the empirical analysis below, our substantive conclusions are largely insensitive to variations in $\phi$.

Let $\mathcal{F}:\Delta^{\mathfrak{F}_m -1}\to\Omega$ denote a mapping from the simplex to a set of possible outcomes $\Omega$. In the context of elections, $\mathcal{F}$ represents an electoral rule, with the identification of the Borda winner being one possible application. By applying $\mathcal{F}$ on each Dirichlet-perturbed profile, we obtain an empirical distribution of electoral outcomes.

Analogous to the percentile bootstrap, an observed outcome is regarded as sufficiently robust if it is reproduced in at least $y\%$ of the replications, with $y=95$ being a conventional choice. Under DMCP, this criterion is applied by retaining the observed outcome as a plausible population outcome whenever at least $y\%$ of the perturbed profiles yield the same result. The choice of $y$ is ultimately context-dependent and should be determined by the researcher in accordance with the empirical setting, much like the choice of a significance level in conventional statistical inference.

To illustrate, consider a survey sample in which candidate 
$x_1$ emerges as the Condorcet winner. The researcher wishes 
to assess the robustness of this finding by accounting for 
sampling uncertainty. To this end, $N$ replicated preference 
profiles are generated, either through conventional 
bootstrapping or by drawing from a Dirichlet distribution. 
The proportion of replications in which $x_1$ remains the 
Condorcet winner provides a quantitative measure of the 
robustness of the observed outcome.

Applying DMCP, we generate $N=10{,}000$ perturbed preference profiles based on the empirical frequency vector $\mathbf{n}=(n_1,n_2,\ldots,n_{\mathfrak{F}_m})$. The corresponding empirical composition is given by
\begin{equation*}
\hat{\mathbf{p}} = \frac{\mathbf{n}}{n} 
= \left(\frac{n_1}{n}, \ldots, \frac{n_{\mathfrak{F}_m}}{n} \right).
\end{equation*}

\section{Empirical Data}\label{data}

We draw on survey data from the Comparative Study of Electoral Systems \citep{CSES2020}, a harmonised dataset comprising nationally representative post-election surveys conducted in almost 60 countries since 1996. We include the first five waves, covering elections through 2021. 

Following established procedures, we transform respondents' party evaluations, recorded on a non-ipsative 11-point like-dislike scale, into individual preference orderings. Because our analysis of cyclical majorities requires at least three alternatives, we exclude elections containing two parties/candidates. When a respondent's evaluation of an alternative is missing, we treat this unrated alternative as last-ranked. The resulting preference orderings allow us to determine the pairwise majority relations among the available alternatives and to identify Condorcet winners and losers whenever they exist.

In total, we analyse data from 222 elections comprising 381,770 individual-level observations (see Table~\ref{tb.summary}). The dataset contains an average of 1,719 respondents and approximately six parties per election, yielding 7,270 distinct party triplets.

\begin{table}[H]
    \caption{Summary statistics and party distribution per election}
    \centering \arrayrulecolor{jgured}
\begin{tabular}{lr|lr} \toprule
\multicolumn{2}{c|}{\textbf{Global statistics}} &
\multicolumn{2}{c}{\textbf{Parties}} \\      \midrule
Total \# of elections     & 222     & $5$ or less  & 51 \\
Avg. \# of  respondents   & 1,720   & $6$          & 77 \\
Total \# respondents      & 381,770 & $7$          & 34 \\
Total \# of triplets      & 7,270   & $8$ or more  & 60 \\ \bottomrule
\end{tabular}
\label{tb.summary}
\end{table}

The complete dataset provides the empirical basis for the two applications presented below. The first uses all 222 elections and their 7,270 party triplets to examine the prevalence of cyclical majorities. The second uses the subset of elections that satisfy the additional requirements to compare outcomes under the Condorcet and Borda rules. The corresponding application section describes these requirements and the resulting analytical sample in detail.

\section{Empirical Prevalence of Cyclical Majorities}\label{cycles}
\subsection{Case Study: Swiss National Election 2011}\label{sec.swiss}
In order to illustrate our approach and benchmark it against bootstrapping, we exemplify the comparison on one of the 222 election cases in the CSES dataset: the 2011 Swiss National Election. We apply the Condorcet method to assess the prevalence of cyclical majorities across all party triplets.

The 2011 Swiss dataset comprises seven parties, yielding $\binom{7}{3}=35$ distinct triplets. The parties with the highest (predicted) number of pairwise victories are the \textit{Christian Democratic People's Party}, the \textit{Social Democratic Party}, and the \textit{Evangelical People's Party}. In the original survey, these parties are coded as $B$, $D$, and $F$, respectively.\footnote{
	The other parties in the sample are the Swiss People's Party ($A$), the Liberals ($C$), the Green Party ($E$), and the Ticino League ($G$). 
}

\begin{table}[H]
	\caption{Frequencies of orderings found in the \citeauthor{CSES2020} data for the three parties with the highest number of pairwise wins in the 2011 Swiss election.}
	\centering
\begin{tabular}{lr| lr| lr}
	\toprule
	Triplet & Freq. & Triplet & Freq. & Triplet & Freq. \\ 
    \midrule
	$B\succ D \succ F$ & 191 &
	$D\succ B \succ F$ & 140 &
	$D \sim F \succ B$ & 105 \\
	
	$D\succ F \succ B$ & 190 &
	$B\succ D \sim F$  & 129 &
	$F\succ B \succ D$ & 104 \\
	
	$F \succ D \succ B$ & 182 &
	$D\succ B \sim F$  & 125 &
	$F\succ B \sim D$ & 96 \\
	
	$B\succ F \succ D$ & 176 &
	$B\sim F \succ D$ & 109  &
	$B\sim D \succ F$ & 60  \\ 
	\bottomrule
\end{tabular}
	\label{tb.swiss11}
\end{table}

Table~\ref{tb.swiss11} reports the observed frequencies of preference pre-orders over the triplet ${B,D,F}$. We exclude \textit{non-concerned} voters ($B\sim D\sim F$), as their preferences do not affect the pairwise majority relations. Based on the frequencies reported in Table~\ref{tb.swiss11}, $D$ defeats $B$ by 742 to 709 votes, $B$ defeats $F$ by 696 to 677 votes, and $D$ defeats $F$ by 706 to 667 votes.

\begin{figure}[h]
	\centering
\begin{tikzpicture}[scale = 1]
	\tikzstyle{mynode}=[fill=white,circle,draw,minimum size=1.5em,inner sep=2pt]
	\tikzstyle{mylabel}=[fill=white,circle,inner sep=0.5pt]
	\node[mynode] (A) at (0,0) {B};
	\node[mynode] (B) at (2,2) {D};
	\node[mynode] (C) at (4,0) {F};
	\draw[->, >=stealth, thick, jgured] (B) edge node[mylabel] {\small$33$} (A);
	\draw[->, >=stealth, thick, jgured] (B) edge node[mylabel] {\small$39$} (C);
	\draw[->, >=stealth, thick, jgured] (A) edge node[mylabel] {\small$19$} (C);
\end{tikzpicture}
\caption{2011 Swiss National Election: Margin Graph}
\label{fig.margingraph}	
\end{figure}
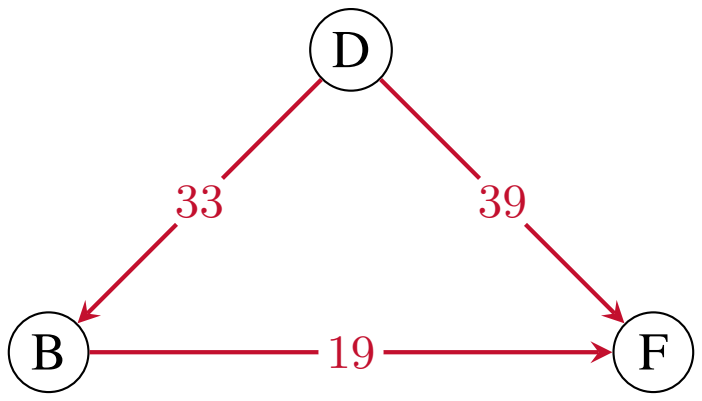

Figure~\ref{fig.margingraph} illustrates these pairwise majority relations using a margin graph. Although the resulting majority relation is transitive, its robustness warrants closer examination. In particular, reversing the majority relation between $D$ and $F$, while leaving the other two relations unchanged, would produce a Condorcet cycle. The corresponding margin amounts to just 39 votes out of 1,373 respondents expressing a strict preference between these alternatives (approximately $2.8\%$). This relatively narrow margin suggests that the observed transitivity may be sensitive to sampling variability. We emphasise that the triplet ${B,D,F}$ is only one of the 27 triplets considered in our analysis and is presented here for illustrative purposes.

\subsubsection{Bootstrap}
Following the standard bootstrap procedure, we generate 10{,}000 replications of the original sample by sampling with replacement. We then apply the Condorcet method to each replication and regard the absence of cyclical majorities as insufficiently robust if cycles occur in more than 5\% of the replications. For the implementation, we use the corresponding function from the \texttt{vote} package in \faRProject{} \citep{vote2021}. This procedure closely follows that employed by \citet{BarbaroKurella2025}.

\subsubsection{DMCP}
The frequencies reported in Table~\ref{tb.swiss11} sum to $\mathcal{N}=1{,}607$ respondents. For instance, the ordering $B\succ D\succ F$ accounts for an observed proportion of $\hat p_1=\tfrac{191}{1607}\approx 0.119$, with the remaining proportions calculated analogously. Together, these proportions constitute the empirical preference profile $\hat{\mathbf p}=(\hat p_1,\hat p_2,\ldots)$. Following our specification $\boldsymbol{\alpha}=\phi\mathbf n$, we generate Dirichlet perturbations $\tilde{\mathbf p}^{,j}$ centred on the empirical profile.\footnote{
	We use the \texttt{MCMCpack} package in \faRProject{} \citep{mcmcpack} to generate the Dirichlet perturbations.
} As in the bootstrap analysis, we apply the Condorcet method as the aggregation function, evaluating it for the empirical profile and each perturbed profile. As with bootstrapping, we regard the absence of cyclical majorities as insufficiently robust if cycles occur in more than 5\% of the replications.

\subsubsection{Comparison}
Table~\ref{tb.compareSwiss2011} compares the frequencies of cyclical majorities obtained from bootstrap replications and DMCP perturbations. For 26 of the 35 triplets, a Condorcet winner emerged in every replication under both methods. Among the remaining nine triplets, cyclical majorities were generally rare. For example, in the triplet $\{B,C,D\}$, only one of the 10{,}000 bootstrap replications produced a cycle, while the corresponding frequency under DMCP was similarly negligible (0.03\%).

\begin{table}[h] \centering
	\caption{Frequencies of cyclical majorities in bootstrap replications and DMCP perturbations}
	\begin{tabular}{lll|lll|lll} \toprule 
		Triplet & Boot & DMCP & Triplet & Boot & DMCP & Triplet & Boot & DMCP \\ \midrule 
		BCD & 1   &3  & BCE & 9     &13   & BCF  & 334 &412  \\
		BCG & 7   &7  & BDF & 348 &439  & CDF  & 3      &3  \\
		CEF  & 32 & 38  & CEG & 87   &88  & CFG & 2      &0    \\
		DEF  & 7   &10   &         &         &   &        &         & \\ \bottomrule
	\end{tabular}
	\label{tb.compareSwiss2011}
\end{table}

For two triplets, ${B,D,F}$ and ${B,C,F}$, cyclical majorities occur more frequently under both procedures. Nevertheless, their incidence remains below 5\% in each case, meaning that the absence of cyclical majorities satisfies our 95\% robustness criterion. Overall, the two approaches yield remarkably similar results. Their principal difference, however, lies in computational efficiency. The bootstrap analysis was conducted on a high-performance computing (HPC) cluster using 40 cores for parallel processing, yet required approximately 100 minutes to complete. Given that the CSES dataset comprises 222 election cases, of which only one is examined here, this computational effort illustrates the considerable resources that would be required to extend the bootstrap analysis to all triplets across the full dataset. 

Extending the bootstrap to all party triplets would require approximately three weeks of continuous parallelised high-performance computation and entail an energy consumption of roughly 111,9\,kWh, equivalent to 20 days of electricity consumption for a German 2-person household at 2,000kWh per year. 

By contrast, DMCP evaluated all 35 Swiss triplets in approximately one second on a standard Linux laptop without parallelisation. This demonstrates that DMCP delivers results comparable to bootstrapping while using only a negligible fraction of the computational time and resources. This efficiency enables us to extend the analysis to all triplets across the 222 elections.

\subsection{Cyclical Majorities Across 7{,}270 Party Triplets}\label{prevalence}
Having demonstrated our approach with a case study from Switzerland, we now report results from 7,270 party triplets (refer back to Table~\ref{tb.summary}) across 222 elections. Again, the $\hat{\mathbf{p}}$ for each triplet was perturbed 10,000 times, such that our overall results are based on roughly 72.7 million Dirichlet perturbations. 

The absence of a Condorcet paradox satisfies our 95\% robustness criterion for 7,232 of the 7,270 assessed triplets, or approximately 99.5\%. Only 38 triplets exhibit cyclical outcomes in more than 500 of the 10,000 perturbations, exceeding the 5\% frequency threshold. These results show that the absence of cyclical majorities is highly robust across the elections considered. The remaining 38 cases do not provide conclusive evidence that the underlying electorates exhibit cyclical majorities; they indicate that the no-cycle classification is sensitive to perturbations of the estimated preference profiles.

We run our analyses on a standard computer using 12-core parallelisation. Generating and evaluating approximately 72.7 million Dirichlet perturbations required around four minutes. This stands in stark contrast to bootstrapping, which—even under substantially higher levels of parallelisation—would have required approximately three weeks of computation.

Our results remain robust to alternative values of the precision parameter $\phi$, namely $0.50$, $0.75$, $1.25$, and $1.50$. These values generate more or less dispersed perturbations around the empirical profiles than the baseline specification. Across all specifications, approximately 99.25-- 99.50\% of the triplets remain below the 5\% frequency threshold.

\section{Conclusion}\label{conclusion}
This paper provides the first comprehensive empirical assessment of the prevalence of cyclical majorities across more than 7,200 triplets of alternatives (parties or candidates). Rather than relying on simulated data, we draw on empirical survey data from the Comparative Study of Electoral Systems (CSES), which have also been used in recent research examining the prevalence of Condorcet winners. Our findings indicate that cyclical majorities are of negligible empirical relevance. This result remains robust when accounting for statistical uncertainty. 

To address statistical inference, we develop a computationally efficient alternative to the conventionally used bootstrap approach: the Dirichlet Monte Carlo Perturbation (DMCP). By perturbing compact preference profiles rather than repeatedly resampling respondent-level observations, DMCP allows for a very large number of replications at modest computational cost. 

The comparison with conventional bootstrapping demonstrates that the computational gain from applying DMCP does not produce substantively different conclusions in the applications considered. In the 2011 Swiss National Election, DMCP and bootstrapping yield closely comparable frequencies of cyclical majorities across party triplets, while DMCP requires only a negligible fraction of the computational time. 

DMCP is not confined to the analysis of cyclical majorities. It can be applied to other social choice outcomes whenever the relevant aggregation rule can be evaluated from a finite-dimensional compositional representation of individual preferences. Potential applications include inference on  outcomes under other voting rules, or parliamentary seat allocations.

\bibliographystyle{elsarticle-harv}


\end{document}